\documentclass[12pt]{article}
\usepackage[latin9]{inputenc}

\usepackage{wrapfig}
\usepackage{units}
\usepackage{amsbsy}
\usepackage{amstext}
\usepackage{amsmath}
\usepackage{graphicx}
\usepackage{amssymb}
\usepackage{color}

\makeatletter

\usepackage{times}

\newenvironment{sciabstract}{%
\begin{quote} \bf}{\end{quote}}

\title{Uniaxial orbital magnetism in lightly doped superconducting cuprates}

\author{William Li\`ege$^{1}$,  Dalila Bounoua$^{1\ast}$, Toshinao Loew$^{2}$,\\
 Fr\'ederic Bourdarot$^{3,4}$, St\'ephane Raymond$^{3,4}$, Arno Hiess$^{3,5}$,  \\
Paul Steffens$^{3}$, Yvan Sidis$^{6}$, Philippe Bourges$^{1\ast}$\\
\\
\normalsize{$^{1}$ Universit\'e Paris-Saclay, CNRS, CEA, Laboratoire L\'eon Brillouin, 91191 Gif-sur-Yvette, France}\\ 
\normalsize{$^{2}$ Max Planck Max Planck Institute for Solid State, Heisenbergstrasse 1, Research 70569 Stuttgart, Germany}\\
\normalsize{$^{3}$ Institut Laue-Langevin, 71 avenue des martyrs, Grenoble 38000, France}\\
\normalsize{$^{4}$ Universit\'e Grenoble Alpes, CEA, IRIG, MEM, MDN, Grenoble 38000 , France}\\
\normalsize{$^{5}$ European Spallation Source ERIC, P.O. Box 176, 221 00 Lund, Sweden}\\
\normalsize{$^{6}$ Universit\'e de Lorraine, CNRS, Institut Jean Lamour, F-54000 Nancy, France}\\
\\
\normalsize{$^\ast$To whom correspondence should be addressed, e-mail:}{dalila.bounoua@cea.fr, philippe.bourges@cea.fr}
\\
}

\makeatother

\begin{document}

 \baselineskip24pt


\maketitle

\begin{sciabstract}

The concept of intertwined orders has been recently introduced to explain the cascade of seemingly distinct electronic instabilities observed in the complex phase diagram of high-T$_{C}$ superconducting cuprates as a function of doping. In particular, the underdoped region of their phase diagram exhibits the mysterious pseudogap (PG) that hosts intra-unit cell (IUC) electronic instabilities breaking discrete symmetries (time-reversal, parity, rotation) and followed by an incipient charge density wave (CDW) instability, further breaking lattice translation symmetry and competing with d-wave superconductivity. The IUC orders are discussed either in terms of a Loop Current state, associated either with orbital magnetism or an electronic nematic state, yielding uniaxial anisotropies.  In lightly doped $YBa_{2}Cu_{3}O_{6.4}$, our polarized neutron diffraction experiments, carried out on twin-free single crystals, support the existence of a uniaxial orbital magnetism order, settling below $\sim$ 200-250K. It is characterized by a planar propagation vector $(0.5,0) / (0,0.5)$ and displays a strong  {\bf k}-space anisotropy along {\bf a*}. That is precisely the direction of the uniaxial anisotropy, reported at similar doping, in the low energy spin antiferromagnetic fluctuations around $(0.5,0.5)$ and considered as the hallmark of an electronic nematic instability. Our study  provides a missing link between loop currents and electronic charge nematicity. 

\end{sciabstract}


Superconducting cuprates are remarkable, not only because of their high superconducting critical temperatures, but also owing to the occurrence of a mysterious state of matter, the pseudogap phase in a wide range of hole doping, out of which superconductivity emerges \cite{Keimer15}. Below its onset temperature T*, this state is characterized by the disappearance of large portions of the Fermi surface, which reduces to Fermi arcs. According to ultra-sound \cite{Shekhter13} and torque measurements \cite{Sato17}, the pseudogap phase should be a true symmetry breaking state. However, the nature of the order parameter and the broken symmetries remain elusive. There are several experimental evidences showing that discrete symmetries are likely to be broken at T* \cite{Bourges21}, such as the inversion symmetry as reported by second harmonic generation \cite{Zhao17}, the time reversal symmetry \cite{Xia08,Zhang18} and the fourfold symmetry as reported by torque measurements \cite{Sato17}. 

Using polarized neutron diffraction, a {\bf q}=0  magnetic order, signature of the time reversal breaking symmetry, has been reported  first in YBa$_2$Cu$_3$O$_{6+x}$ (YBCO) and later in three other cuprates families\cite{Bourges21,Fauque06,Li08,deAlmeida12}. The signal shows up at a temperature that basically matches T* in the wide  hole-doping range p= [0.09-0.2] \cite{Bourges21} (the relation between the oxygen level x and the doping p is given in ref. \cite{Liang06}). The signal is associated with the presence of an intra-unit cell (IUC) antiferromagnetism. Such a magnetism can be produced by a loop current phase, as it is suggested  in various approaches in relation with the pseudogap physics \cite{Varma06,Scheurer18,Varma19,Sarkar19,Varma20}.  In addition to the {\bf q}=0 magnetism which is 3D and at rather long range,  a quasi-2D and short range magnetism exists in YBCO with a planar propagation wave vector (0.5,0) and (0,0.5) \cite{Bounoua22,Bounoua23}, named {\bf q}=1/2 magnetism, as it breaks the lattice symmetry.  Its in-plane correlation length is found to correspond to $\sim$ 6-8 unit cells\cite{Bounoua22,Bounoua23}.  Interestingly, the orbital magnetism  character of both signals is demonstated by (i) the observation of a magnetic moment pointing predominantly along the {\bf c}-axis perpendicular to the CuO$_2$ planes and by (ii) its specific magnetic form and structure factors \cite{Bounoua23,Bounoua26}. Strikingly, the {\bf q}=1/2  and  {\bf q}=0  magnetic signals share the same temperature and doping dependencies \cite{Bounoua22,Bounoua23,Bounoua26}  suggesting a common origin, for which  a complex magnetic texture made of loop currents has then been proposed to account for both kinds of orbital magnetism within a unique picture.

In contrast, the low doping electronic states of several high-temperature  superconducting cuprates are known to host important one-dimensional electronic instabilities. For instance, in the archetypical (La,Nd)$_{2-x}$(Sr,Ba)$_x$CuO$_4$ cuprate family,  uniaxial spin  and  charge  order (so-called "stripes") occur at low temperature indicating that both translational and rotational symmetries of the cuprate square lattice are spontaneously broken \cite{Tranquada20}.
In the other widely  studied YBCO orthorhombic family, the incipient CDW disappears in the lightly doped regime  (p$\lesssim$0.09)  \cite{Blanco-Canosa14}. Instead,  over a certain doping range (0.06$\lesssim$p$\lesssim$0.09), an electronic nematic phase is stabilized \cite{Hinkov08,Haug10} in relation with the in-plane anisotropy of the resistivity,  for instance below $\sim$150K in YBCO$_{6.45}$ \cite{Hinkov08}.  Nematicity is characterized by an  incommensurate modulation of the spin fluctuations along a given direction a*  of  the macroscopic orthorhombic crystal structure imposed by 1D CuO chains lying in between the CuO$_2$ bilayers. In this lightly doped regime, on the one hand, the {\bf q}=0 signal collapses and becomes only observable at low temperature YBCO$_{6.45}$ (p$\sim$0.09) \cite{Baledent11}, way below T*, suggesting a competition with an antiferromagnetic spin instability. On the other hand, the fate of the {\bf q}=1/2 magnetic signal is unknown at such a low doping. Therefore, it is important to assess the possible relationship between the nematic electronic state and these magnetic signals at {\bf q}=0 and {\bf q}=1/2. To do that, we need to probe their evolution at low doping in YBCO, closer to the point where spin antiferromagnetic ordering become predominant. 

\begin{figure}
\begin{centering}
\includegraphics[width=17cm]{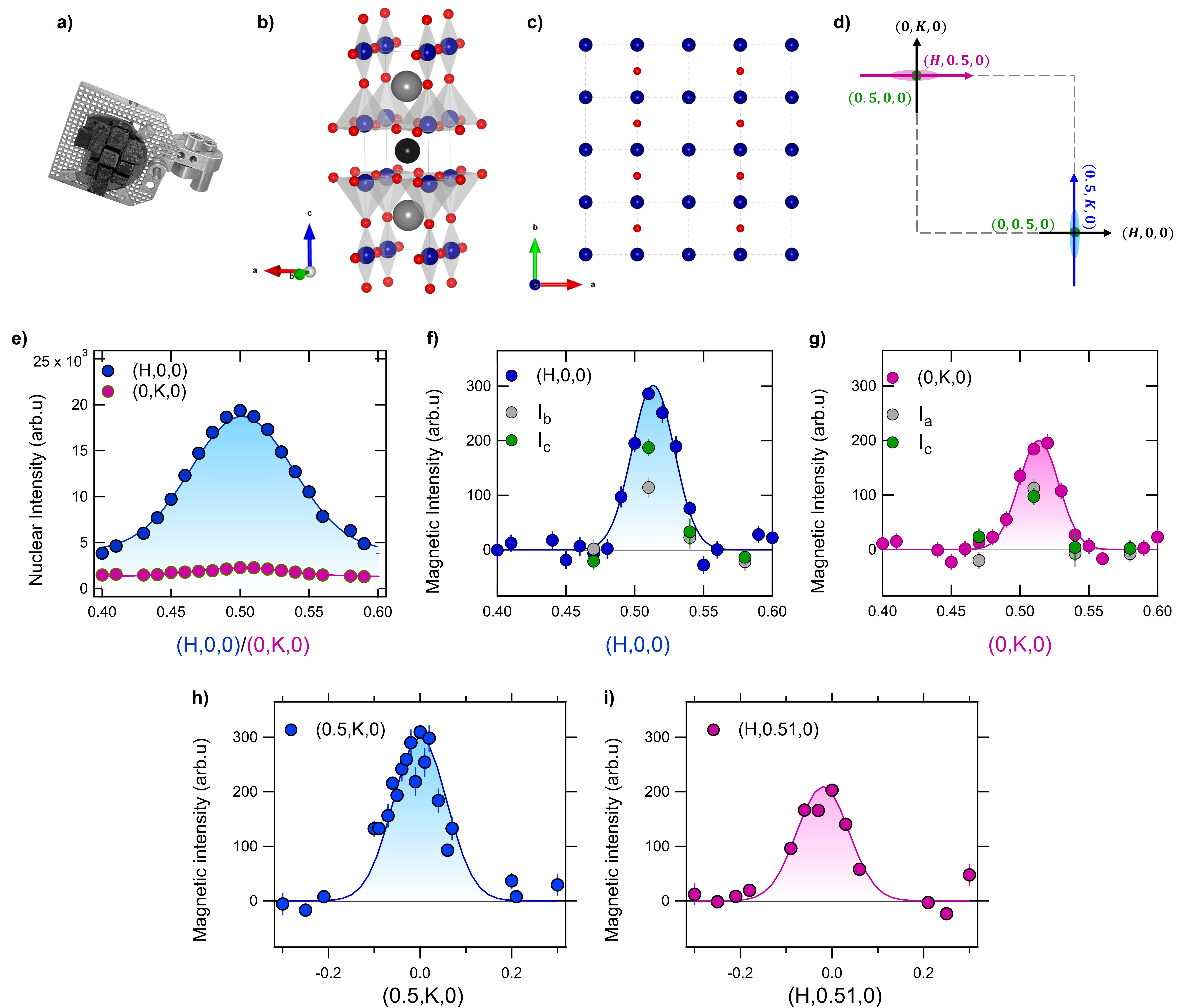} 
\par\end{centering}
\clearpage
\caption{\label{Fig1} \textbf{Anisotropic in-plane magnetism in detwinned $\bf YBa_{2}Cu_{3}O_{6.4}$ at T=5K}:
 \textbf{(a)} Sample photography.  \textbf{(b)} YBCO crystal structure \textbf{(c)}  Ortho-II oxygen superstructure in YBCO.  \textbf{(d)}  HK-scattering plane with  (1,0,0) and (0,1,0)  in-plane directions. The ellipsoids represent the size of the observed magnetic scattering. 
\textbf{(e)} Superposed H- and K-scan at T=5K across (0.5,0,0) (respectively (0,0.5,0)) in NSF channel with the neutron spin polarization parallel to \textbf{Q}  (labelled polarization \textbf{X}), NSF$_X$, showing the nuclear scattering from the (Ortho-II) type chains superstructure.   \textbf{(f-g)}  Longitudinal H- and K-scan at T=5K across (0.5,0,0) (respectively (0,0.5,0)) showing the magnetic scattering along both directions and the magnetic components $I_{a}$, $I_{b}$  and  $I_{c}$ (see text). The magnetic scattering appears as a Gaussian signal centered around H(or K)=0.5.  \textbf{(h-i)} Transverse scans for both directions.  The magnetic scattering appears as a Gaussian signal centered around H(or K)=0. All data were measured on {$IN12$} TAS with the sample aligned in the HK scattering plane. Lines are fits to the data. Scans in panels \textbf{(f-i)} are background subtracted, related raw neutron data are shown in  Fig. S1 (Supplementary information B).  Error bars represent one standard deviation 
}
\end{figure}

Here, we use polarized neutron diffraction (PND) experiments to evidence  the {\bf q}=1/2 magnetic signal and the absence of the  {\bf q}=0 one in a lightly doped YBCO$_{6.4}$ sample. Our sample  (see photography in Fig. \ref{Fig1}.a)  was made of hundreds co-mounted detwinned single crystals glued on an Al plate, each crystal having a superconducting temperature of  T$_c$=20K yielding a hole doping level of p=0.07 (see Methods).  
The YBCO structure is orthorhombic with CuO$_2$ bilayer planes and CuO chains running parallel to the b-axis as shown in Fig. \ref{Fig1}.b.   At this doping level, the sample adopts an ortho-II-type oxygen ordering within the CuO chains \cite{Andersen99,Zimmermann03}, characterized by alternating filled and empty finite-length chains, corresponding to a periodicity of one filled chain for every two CuO bonds along the a-axis (see Fig. \ref{Fig1}.c).  The sample was oriented in a series of successive experiments, so that wave-vectors of the form  \textbf{Q}= (H,K,0), (H,0,L) and (0,K,L) in reciprocal space were accessible for PND measurements. We first report the PND results with wave-vectors spanning the HK-plane depicted in Fig. \ref{Fig1}.d. For all shown data, standard corrections due to finite neutron polarization were applied \cite{Stewart09} (see supplementary information B).  Fig. \ref{Fig1}.e presents the data in the Non-Spin-Flip (NSF) channel where only the nuclear scattering is present.  The characteristic peak at H=0.5 corresponds to the ortho-II CuO chains structure of Fig. \ref{Fig1}.c. A fit by a Gaussian function shows that the peak is broader (Full Width at Half Maximum: $\Delta^{chains}_H$=0.09  r.l.u.) than the instrumental $Q$-resolution  ($\Delta^{resol}_H$=0.035 r.l.u.) meaning finite-size oxygen chains with a correlation length of $\xi_{chains}\sim 15$\AA\ in agreement with the litterature \cite{Zimmermann03}.  A peak is hardly visible along K  because the sample is detwinned. From these data, one can estimate the sample detwinning to be $\sim$ 95\% in agrement with previous estimate \cite{Haug10}. 

The same longitudinal scans at T=5K in the Spin-Flip channel allows to extract the magnetic scattering and shows a peak at both H=0.5 and K=0.5 (Fig. \ref{Fig1}.f-g). For both peaks, a fit by a Gaussian function yields a FWHM of $\Delta_{//}$=0.035 r.l.u., a value very close to the instrumental Q-resolution width suggesting a very long correlation length  of $\gtrsim 80$\AA\ along both H and K, or $\xi_{//}/a \gtrsim$ 20 much longer than the in-plane correlation length  found at larger dopings \cite{Bounoua22,Bounoua23}. In contrast, the transverse scan across H=0.5   (Fig. \ref{Fig1}.h) and across K=0.5  (Fig. \ref{Fig1}.i), still extracted from the Spin-Flip SF$_X$ channel,  are much broader than the resolution and the sample mosaicity.  The raw data are shown in Fig S1 and S2 in the supplementary information. Fitting with a Gaussian line, one gets a transverse width $\Delta_{\perp}$=0.12 r.l.u for H=0.5  and K=0.5,  yielding   $\xi_{\perp}$= 8 $\pm$ 1 \AA\ along both tranverse directions after deconvolution from the resolution.   The correlation length, being one order of magnitude larger in the longitudinal direction than in the transverse one,  reveals a strong uniaxial character of  {\bf q}=1/2 magnetic response. This observation is at variance with larger doping level where the magnetic correlations were isotropic in the CuO$_2$ plane\cite{Bounoua22,Bounoua23}.  Meanwhile, the measured intensity at (0.5,0) is 40\% larger than at (0,0.5), {\it i.e.} $I(1/2,0)\simeq 1.4 I(0,1/2)$, showing a net inbalance between the {\bf q}=1/2 magnetic domains spread along {\bf a} and {\bf  b} directions. 

 Subsequent experiments were performed with the sample mounted in the HL plane on IN12 and in the KL plane on ThALES  (see Supplementary Material, A.1). Figs. \ref{Fig2}.a-b show the full magnetic intensity along H- and K- scans obtained from two different experiments using the XYZ-polarisation analysis (XYZ-PA)  (see Supplementary Material). The agreement with  Fig. \ref{Fig1}.f is excellent as concerns the widths. However, the anisotropy between both directions  is found to be $I(1/2,0)\simeq 2.1 I(0,1/2)$,  while still showing a larger intensity along  {\bf a} with an anisotropy ratio that differs from the results in HK plane as we will discuss in the next paragraph.  

 Using XYZ-PA, one can determine the amplitude of the different magnetic components contributing to scattering intensity, $I_i \propto <m_i>^2$, with i={a,b,c} and $m_i$ the related magnetic moment : i) the out-of-plane component (along c),  $I_c$  and ii)  the in plane magnetic components, $I_b$ for H=0.5 and $I_a$ for K=0.5. The different components are represented in Fig. \ref{Fig1}.f-g, for the measurements in the HK plane whereas they are shown in Fig. \ref{Fig2}.c-d  for HL and KL scattering planed. First, one notices that the in-plane components are similar, $I_b$=$I_a$, at both {\bf Q}-positions consistently  among the different results. In contrast, the out-of-plane component, $I_c$, is much larger at H=0.5 than K=0.5 with $I_c({1/2,0})\simeq 2 I_c({0,1/2})$ in the HK plane (Fig. \ref{Fig1}.f-g)  and $I_c({1/2,0})\simeq 3 I_c({0,1/2})$ (Fig. \ref{Fig2}.c) when L is lying within the scattering plane. That difference arises (at least in part) from the broader longitudinal instrumental resolution of Thales compared with IN12. The anisotropy of the magnetic intensity between both {\bf Q}-positions  therefore arises exclusively from the out-of-plane component: $I_c$ is the largest contribution corresponding to about 80\% of the total intensity for H=0.5 but only about 50\% of the total intensity for K=0.5. 

Fig. \ref{Fig2}.e shows the L-dependence of the magnetic intensity deduced by  XYZ polarization analysis. One  observes a peak maximum for L=0. A weak  intensity is however still visible at larger L. The vanishing of the intensity along the c-axis reminds the related behaviour at larger doping \cite{Bounoua23}. XYZ polarization analysis further allows us to separate the $L$-dependence of each magnetic component: the out-of-plane component (along c), $I_c$ (Fig. \ref{Fig2}.f)  and the in-plane one, $I_b$ for H=0.5 in Fig. \ref{Fig2}.g. The two components seem to exhibit different widths along the {\bf c}-axis with a sharper peak found for the  out-of-plane component, which can be associated with a correlation length of  $\xi_{c}\sim $13 \AA\ compared with only  $\xi_{c}\sim $9 \AA\ for the in-plane component \color{black}. Interestingly, the difference in correlation length along {\bf c} may explain the different anisotropic ratio discussed above that depends on sample orientation. This could be a consequence of the anisotropic nature of the instrumental resolution, where in the HK-plane, the broad vertical resolution integrates more the broader in-plane component along L rather than the  out-of-plane component, yielding a reduced $I_c/I_a$ anisotropy. 

It is interesting  to estimate the amplitude of the magnetic intensity in absolute units. Following  the exact same procedure developed in our previous report at larger doping \cite{Bounoua22}, where one needs to implement the measured correlation lengths \cite{Bounoua22}, the magnetic structure factor (summing both components) has been found to be 0.5$\pm$ 0.1 mbarn at {\bf Q}=(1/2,0,0) and 0.3 $\pm$ 0.1 mbarns at {\bf Q}=(0,1/2,0) demonstrating a clear {\bf k}-space anisotropy of the magnetic structure.  This contrasts with the results at larger doping where an isotropic magnetic scattering was found, amounting to $\sim$ 0.3 mbarns in YBCO$_{6.6}$\cite{Bounoua22} and   $\sim$ 0.1 mbarns in YBCO$_{6.9}$\cite{Bounoua23}. 

The temperature dependence of the  {\bf q}=1/2 signal is shown  Fig. \ref{Fig3}.a at  {\bf Q}=(0.5,0,0) where the magnetic signal decreases noticeably around an inflexion point,T$_{mag} \sim$200K, flattens near $\sim$250K but the intensity does not fully disappear at higher temperature. The T-dependence corresponds to the superposition of the out-of-plane magnetic response,  that vanishes  at high temperature  (Fig. \ref{Fig3}.b), while the weaker in-plane magnetic responses, $I_b$ hardly varies with temperature. The same trends are consistently observed for  {\bf Q}=(0,0.5,0) (see Supplementary Figure S4).

For completeness, we also investigated the  {\bf q}=0 magnetic response. Following previous studies \cite{Fauque06,Baledent11,Mangin17}, we report in Fig. \ref{Fig3}.c the temperature dependences of the inverse of the flipping ratio at the Bragg position  {\bf Q}=(0,1,1) where a magnetic signal has been previously observed at higher doping \cite{Fauque06,Baledent11}. The measurement is done for the three XYZ polarizations.  A similar monotonic behavior is observed for all polarizations, indicating the absence of a  {\bf q}=0 magnetic signal in YBCO$_{6.4}$ within our detection limit. Such a signal would instead be expected to produce an upturn upon cooling in the shown curves, as observed in YBCO$_{6.45}$\cite{Baledent11}. By comparison with the nuclear NSF$_X$ intensity of the Bragg peak {\bf Q}=(0,1,1) at 1.5K,  the magnetic response has to be $\leq$ 0.05 mbarn at this position assuming a long-range magnetic ordering at {\bf q}=0. This value is about 6 times smaller than the order of magnitude of the  {\bf q}=0 magnetism measured in YBCO$_{6.6}$ at {\bf Q}=(0,1,1), which is about 0.3 mbarn \cite{Fauque06,Bourges18}. The absence of the {\bf q}=0  magnetism at such a low doping reminds the recently reported vanishing of this signal at low doping in HgBa$_2$CuO$_{4+\delta}$ \cite{Anderson25}. 

One crucial question is how one can describe these new data, in particular in the frame of previously discussed loop currents hidden texture  \cite{Bounoua22,Bounoua23,Bounoua26}. First, one should stress that among the various discussed models \cite{Bounoua22}, only the loop currents phase breaking the lattice translation symmetry was capable to describe the  {\bf q}=1/2 magnetism.  For instance, copper spin moment models are not consistent with the observed form factor along {\bf c*} \cite{Bounoua26}. The building block of orbital loop current phases, referred to as CC-$\Theta_{II}$ \cite{Varma06,Varma20}, corresponds to a coherently circulating phase between copper and oxygen orbitals within the CuO$_2$ planes,  yielding two opposite orbital magnetic moments perpendicular to the plane that can be probed with neutron diffraction. The orbital magnetism produced by loop currents  can account for the {\bf c}-axis component,  $I_c$. At variance, the interpretation of  the in-plane component (while being systematically reported in  cuprates  \cite{Tang18}) is not straighforward in terms of loop currents, even if  few possible explanations  have been proposed in the literature  \cite{Bourges21}. The CC-$\Theta_{II}$ state with {\it m\underline{m}m} symmetry \cite{Varma06} is represented in  Fig. \ref{Fig3}.e with its fourfold degenerate  ground states. It can be equivalently described by a polar anapole vector either located at the copper site (as in Fig. \ref{Fig3}.e) or at the center of the unit cell \cite{Bourges21}. The four degenerate ground states correspond to a ${\pi/2}$ rotation of the anapole vector. To explain the {\bf q}=1/2 magnetism, one only needs to build loop currents correlations between different unit cells \cite{Bounoua22,Bounoua23,Bounoua26}. As an illustration, Fig. \ref{Fig3}.f-g, show a set of 1D magnetic patterns, consistent with the main body of PND observations.  Longer-range correlations involving antiparallel arrangements of the anapoles break the lattice translation symmetry along the longitudinal direction, while shorter-range correlations involving parallel arrangements of the anapoles are present in the transverse direction. The anisotropy of the $I_c$ component suggests that the population of these 1D clusters is twice larger along {\bf a*} than {\bf b*} (Fig. \ref{Fig3}.g).

From these data, one can update in Fig. \ref{Fig3}.d the YBCO phase diagram \cite{Bourges21,Bounoua26} where we report the broken discrete symmetries in addition to the {\bf q}=0 and {\bf q}=1/2 magnetism. Here unexpectedly in YBCO$_{6.4}$, the uniaxial {\bf q}=1/2 magnetic response fully replaces  the {\bf q}=0 signal. It does not only grow in magnitude, but  it further displays a net uniaxial anisotropy in a marked contrast with the biaxial correlations highlighted at larger doping \cite{Bounoua22,Bounoua23}. Interestingly, this happens for doping below 8.5\% where a few electronic properties change in YBCO: (i) the incipient CDW phase disappears  \cite{Blanco-Canosa14}, (ii) the electron pockets are no more observed in quantum oscillations measurements \cite{LeBoeuf11} and  (iii) the spin density wave occurs  with 1D spin correlations which defines the onset of the nematic transition \cite{Hinkov08,Haug10} reported as well  in Fig. \ref{Fig3}.d.  One can also note that the observed uniaxial behavior differs from what would be expected for a charge-ordered signal confined within a natural 1D structure  in spin ladders \cite{Bounoua20} or resulting from an electronic instability, such as stripes in LaSrCuO$_4$ \cite{Baledent10}. 
Here,  this may echo the Lifshitz transition proposed in quantum oscillation measurements in YBCO \cite{LeBoeuf11} to explain the disappearance of electron pockets. 

The onset of the orbital  {\bf q}=1/2 magnetism actually matches the one of the 1D spin correlations. Further, we observe an anisotropy of the orbital moments with a preferential axis along a* which is precisely the direction of the uniaxial anisotropy, reported at similar doping, in the low energy spin antiferromagnetic fluctuations around $(0.5,0.5)$ and considered as the hallmark of  the electronic nematic instability \cite{Hinkov08}. Meanwhile, our result as well nicely compared with the pronounced enhancement of the in-plane resistivity ratio, $\rho_a/\rho_b$, below ~200-250 K \cite{Ando02}. Therefore, the orbital moment signal and anisotropy in YBCO$_{6.4}$ show close correspondence with both the spin fluctuations and the charge transport properties.  All are suggestive of an inherited transition to an electronic nematic state.


\section*{--------------- Methods:} 

 \subsection*{Sample} 

The sample used for the experiment is an assembly of hundreth co-aligned  detwinned single cristals of YBa$_2$Cu$_3$O$_{6.4}$ (YBCO$_{6.4}$) (p=0.07) (T$_c$=30K) \cite{Haug10} (see Fig. \ref{Fig1}.a). They are mounted on an aluminum plate with a total mass of $\sim$2.5g and a mosaic spread of $\sim1.75 ^{\circ}$. Samples were grown using flux techniques then detwinned by uniaxial pressure before being coaligned  following a method described in \cite{Haug10}. Critical superconducting temperature of the YBCO$_{6.4}$ samples was determined by susceptibility measurements using a quantum design Physical Properties Measurement System (PPMS). The orthorhombic lattice parameters of the twin-free sample are  $a=3.88 \text{\AA}$,  $b=3.82 \text{\AA}$ and $c=11.7 \text{\AA}$ at T=5K. The samples are in the Ortho-II phase with oxygen atoms in Cu-O chains along the b-axis \cite{Andersen99}. 

\subsection*{Polarized neutron diffraction}

The PND experiments were carried out on three different neutron instruments of  the Institut Laue Langevin (ILL) at Grenoble (France), corresponding to the triple axis spectrometers (TAS): CRG-IN12, CRG-IN22 and Thales which are described in details in the Supplementary Material \textbf{A}.  

\section*{Data availability}
The data obtained on IN12 at ILL are available at https://doi.org/10.5291/ILL-DATA.5-55-20 and 
https://doi.org/10.5291/ILL-DATA.CRG-3204.  The data obtained on Thales at ILL are available at https://doi.org/10.5291/ILL-DATA.5-55-17. 

\bibliography{papier}
\section*{Acknowledgments}
We acknowledge financial support from the ANR JCJC project NEXUS (Contract ANR-23-CE30-0007-01)
of the Agence Nationale de la Recherche (ANR) French agency and the 2FDN -
F\'ed\'eration Fran\c caise de la Diffusion Neutronique.

 \section*{Methods}
\section*{Author Information}
\subsection*{Contributions}
Y.S. and P.B. conceived and supervised the project; W.L, D.B., Y.S. and P.B. performed the experiments at ILL Grenoble and analyzed the neutron data; F.B., S.R., A.H. and P.S. were local contacts for the neutron experiments. T.L synthesized the single crystal samples; P.B., Y.S. and D.B. wrote the manuscript with further contributions from all authors. All authors contributed to this work, read the manuscript and agree to its contents.

Corresponding authors
Correspondence to Dalila Bounoua or Philippe Bourges.
\section*{Ethics declarations}
\subsection*{Competing interests}
The authors declare no competing interests.

\newpage


\begin{figure}
\begin{centering}
 \includegraphics[width=17cm]{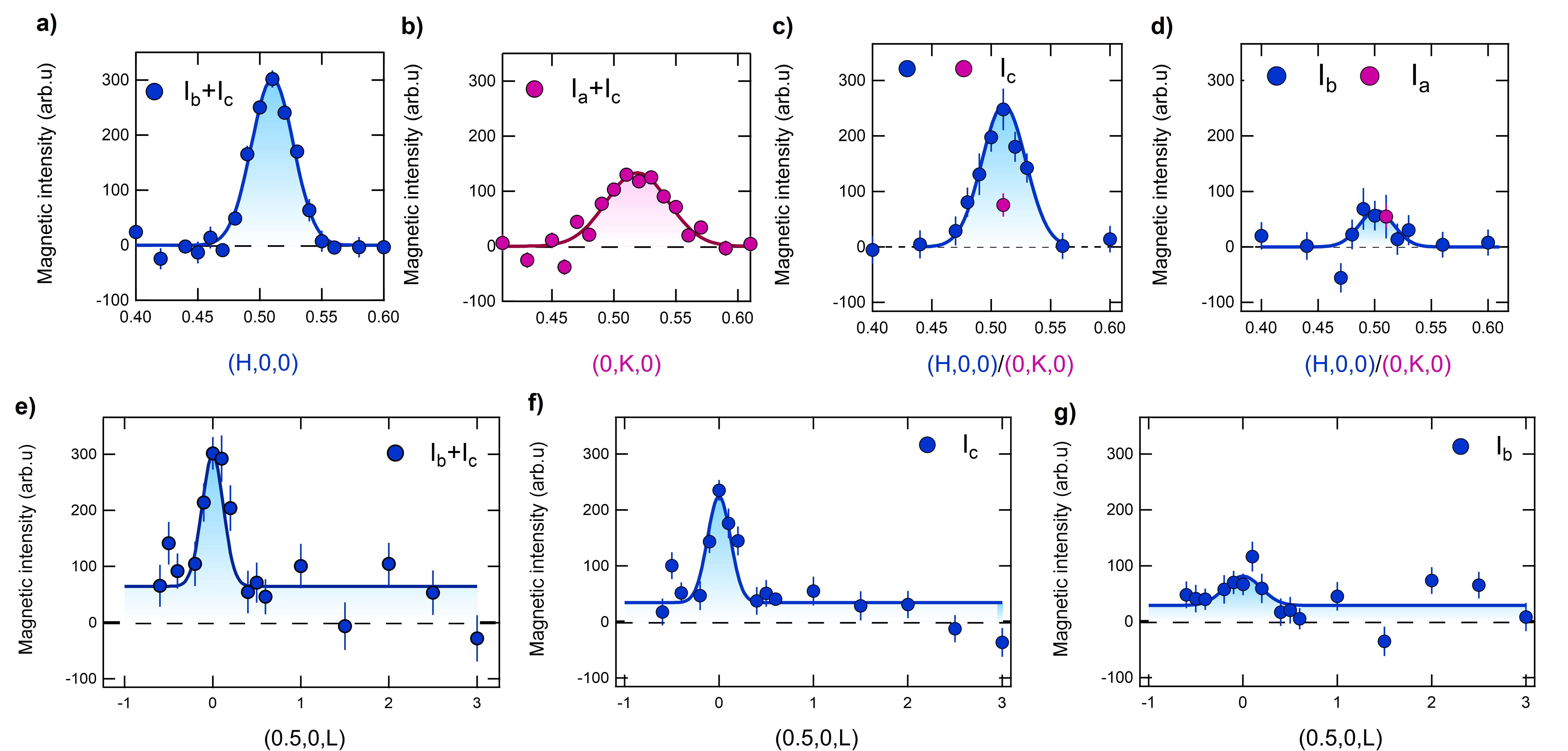} 
\par\end{centering}
\caption{\label{Fig2} \textbf{HKL-dependencies of magnetism in detwinned $\bf YBa_{2}Cu_{3}O_{6.4}$ at T=5K}:
\textbf{(a)}  H-scan across (0.5,0,0) of the magnetic scattering obtained by XYZ-PA.  \textbf{(b)}  K-scan across (0,0.5,0) of the magnetic scattering obtained by XYZ-PA. The intensity obtained from IN12 (H-scan) and Thales (K-scan) has been rescaled together using common {\bf Q}=(0,0,2) Bragg peak intensity. \textbf{(c)} Out-of-plane magnetic component, $I_c$, for both  H and K directions.   \textbf{(d)}  In-plane magnetic component,  $I_{b}$ for H-direction and $I_{a}$ for K-direction. \textbf{(e)}  L-scan across (0.5,0,0) measured in the spin-flip $SF_{X}$ channel. The magnetic intensity appears as a Gaussian signal centered at L=0.  (Raw data are shown in Supplementary information C). \textbf{(f)} Out-of-plane magnetic component, $I_c$, along L direction.   \textbf{(g)}  In-plane magnetic component, $I_b$, along L direction. Lines are Gaussian fits to the data. All scans are background subtracted, related raw neutron data are shown in  Fig. S2 (Supplementary information B).  Error bars represent one standard deviation.  
}
\end{figure}%


\begin{center}
\begin{figure}
\begin{centering}
\includegraphics[width=17cm]{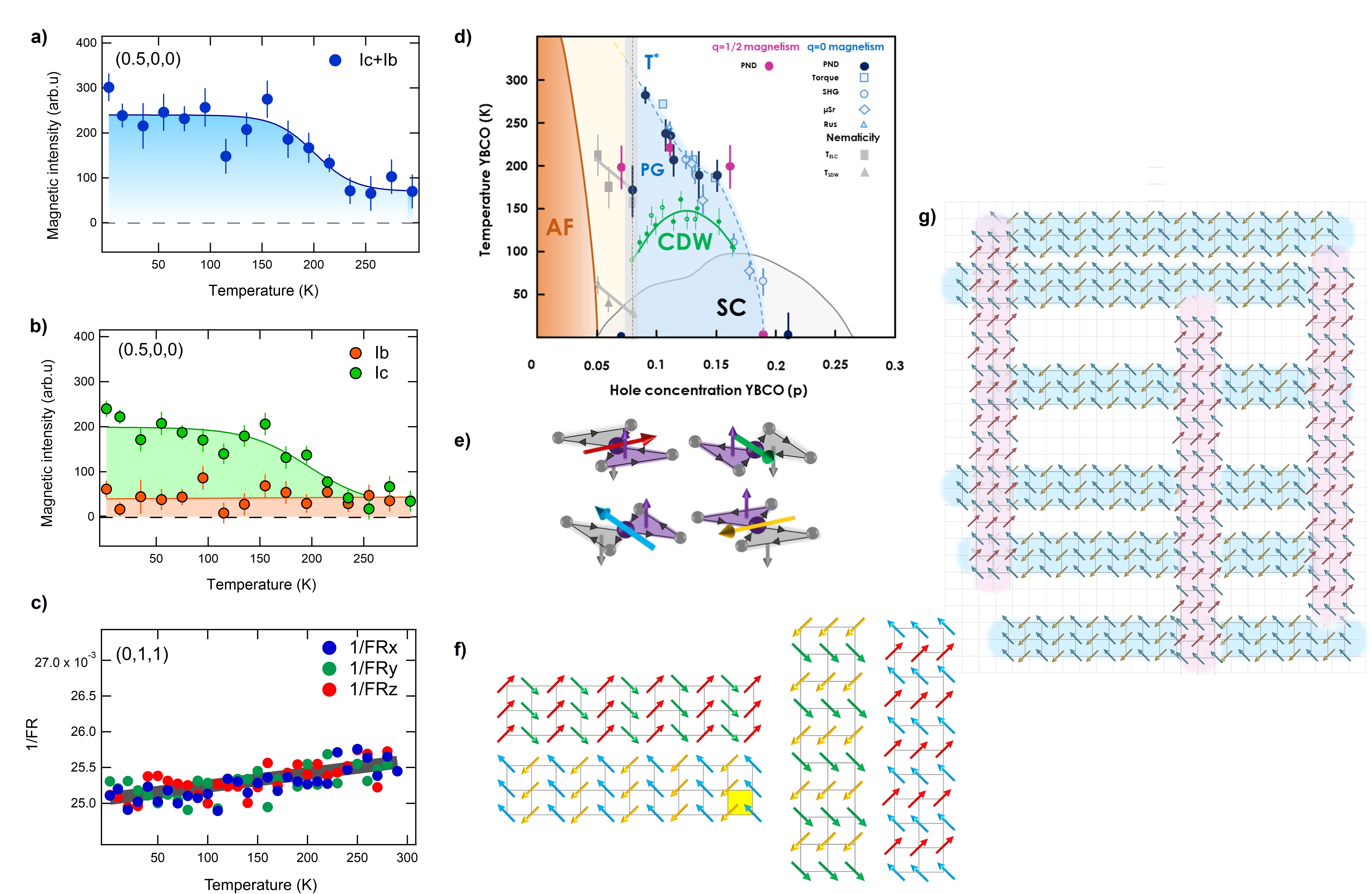} 
\par\end{centering}
\caption{\label{Fig3} \textbf{Uniaxial magnetism in detwinned $\bf YBa_{2}Cu_{3}O_{6.4}$ }:
\textbf{(a)}  Temperature dependence of the magnetic intensity at \textbf{Q}=(0.5,0,0) as deduced from XYZ-PA.  
\textbf{(b)}    Temperature dependence of the magnetic  components   $I_{c}$  and  $I_{b}$ measured at \textbf{Q}=(0.5,0,0).  Scans in panels \textbf{(a-b)} are background subtracted, related raw neutron data are shown in Fig. S3 (Supplementary information B).
\textbf{(c)}  Temperature dependence of the inverse of flipping ratio at the Bragg position (0,1,1) for the three polarization channels XYZ adjusted by a single slope 
Error bars represent one standard deviation.
\textbf{(d)}  ${\rm YBa_2Cu_3O_{6+x}}$ (YBCO)  phase diagram versus hole concentration showing broken symmetries at the pseudogap (PG) temperature (from \cite{Bourges21}). The black gray squares represent the 
the nematic electronic liquid crystal (ELC) transition from Refs. \cite{Hinkov08,Haug10}.
\textbf{(e)} Four possible degenerate ground states of loop currents
\textbf{(f)}  Four horizontal or vertical 1D domains of anapoles  (the yellow square represents a single squared CuO$_2$ unit cell).
\textbf{(g)}  Schematic representation mixing horizontal or vertical 1D domains of anapoles that can describe the neutron data. Domains with opposite anapoles, that can also account for the observed diffraction patterns, are not represented here. }
\end{figure}%
\par\end{center}

\end{document}